\documentclass{article}
\usepackage{graphicx} 

 \usepackage{natbib}
\date{\today} 
\setcitestyle{round}
\title{A Simple Dilemma for QBism}
\author{Emily Adlam}
\date{\today}

\begin{document}

\maketitle

\begin{abstract}
     I use a simple operational scenario to set out a dilemma for the epistemology of QBism, arguing that if  that quantum states are always purely subjective, then either observers cannot use experiments to provide empirical support for the quantum formalism, or observers cannot tell one another about their observed results.  The dilemma is stated without  assuming that observers, measurements or the process of communication are to be modelled within quantum mechanics, so it is not subject to the kinds of responses that QBists have often made to epistemic criticisms. I assess the prospects for QBists to resolve this dilemma, and consider whether phenomenology can help. 
\end{abstract}

\section{Introduction}

When QBism is criticized, a common response is to assert that the criticism is invalid because it imposes on QBism standards that the QBists  do not accept. While such responses are sometimes appropriate, there is a danger that they can end up serving as obfuscation. Thus in this article I aim to state, as clearly and straightforwardly as possible, a dilemma regarding the epistemology of QBism which cannot be dismissed in such a way. 

To do this, I will begin from a scenario described in simple operational terms which do not presuppose anything that the QBist might object to. I will use this scenario to argue that if  that quantum states are always purely subjective, then either observers cannot use experiments to provide empirical support for the quantum formalism, or observers cannot tell one another about their observed results. Either way, it can be seen that regardless of the QBist's broader philosophical commitments, they have  significant difficulties to overcome with regard to the epistemology of quantum mechanics. Moreover, the operational scenario can be stated without  assuming that observers, measurements or the process of communication should be modelled within quantum mechanics itself, so the difficulty cannot be avoided just by restating the point that QBism declines to model these things quantum-mechanically.
 
 Of course, it is certainly possible that the QBists can in fact resolve  these difficulties by appeal to their own distinctive philosophy. But my hope is that if the QBists are willing to make an unambiguous statement about what they consider to be  the appropriate QBist response to the  dilemma, this will  help clarify what  QBism is supposed to be and  how its epistemology is supposed to work, thus providing  a better starting point for future discussions of these subjects. 

 I will begin in section \ref{QBism} by setting out what I take to be some of the central core commitments common to all formulations of QBism; the simple dilemma will be stated in a way which requires only  these core commitments, in order to demonstrate that it applies across all formulations of the view. Then, in section \ref{dilemma}, I will describe the simple dilemma and map out the territory for possible responses. In section \ref{nopastoriented}, \ref{nocommunication}, and \ref{impossibleoutcomes} I will describe the possible responses in more detail and explain why each one seems to face epistemic problems. Finally in section \ref{phenomenology} I will consider whether phenomenology can help resolve the simple dilemma.

\section{QBism \label{QBism}}

There are a variety of different formulations of the QBist view, and the approach has undergone rapid development in recent years \citep{pienaar2025frenchlondonbauerqbism,fuchs2025qbismpolishingpoints,DeBrotaManuscript-DEBQOL}. However, in this article I aim to state a dilemma which is relevant for all formulations of QBism, so rather than targeting any particular version of QBism, in this section I will identify some central QBist commitments which suffice  to formulate the dilemma. It seems reasonable to say that any view which fails to uphold these minimal commitments cannot truly be regarded as a form of QBism.

\paragraph{Subjectivity}

One central QBist commitment is the following \citep{Caves_2002,fuchs2023qbism, fuchs2025qbismpolishingpoints}: 

\begin{quote}
Quantum states are   \emph{purely} subjective. 
\end{quote}

In this article, I will understand this claim about subjectivity  as follows: 

\begin{quote}
There is never any observer-independent fact of the matter about which quantum state(s) are more appropriate for a given system at a given time; any state of the right dimensionality is a valid choice for  some possible observer. 
\end{quote}

And I will understand this to have the following implication: 

\begin{quote}
 If two observers, Alice and Bob, apply quantum mechanics correctly from their own point of view and thereby come to assign two   different quantum states $\psi_A, \psi_B$ to the same  system $S$ at the same time $t$, there can never be any empirical demonstration accessible to both Alice and Bob which gives both of them  a good reason to think that one of these states was probably more appropriate than the other as a characterization of $S$ at $t$.
 
\end{quote}

This implication follows because if it were possible to give some  empirical demonstration which both Alice and Bob are compelled to interpret as evidence in favour of the proposition that $\psi_A$  was  more appropriate than $\psi_B$  or vice versa, then it would not be true that quantum states are always purely subjective, because there would be circumstances in which there exists some intersubjectively accessible  fact of the matter about which quantum state is more appropriate.

Note also that the QBist does not place any limits on the subjectivity of quantum states, which means that the consequence above holds for any pair of states $\psi_A, \psi_B$ of the right dimensionality\footnote{In some presentations of QBism the subjectivity is pervasive enough that one might question whether quantum systems can even have an objectively correct dimension, in which case we could go  further and say that this consequence holds for any pair of quantum states whatsoever. However this is not needed to formulate the simple dilemma, so here I will use only the weaker version of the claim.}. In particular, the QBist must insist that Alice and Bob can assign \emph{mutually orthogonal} states $\psi_A, \psi_B$  to the same system at the same time and still no intersubjectively accessible empirical observation can provide any reason to think that either $\psi_A$ or $\psi_B$ is more likely to be correct. For if this were not so, then in the case of mutually orthogonal states the choice between these states would not be a purely subjective matter, so it would not be true that quantum states are  purely subjective. 

\paragraph{Normativity}
Another central QBist commitment is the following \citep{Caves_2002,fuchs2023qbism,fuchs2025qbismpolishingpoints}: 

\begin{quote}
Quantum mechanics is \emph{normative} - agents ought to form and update their beliefs about systems falling in the quantum regime using the mathematical formalism of quantum mechanics\footnote{The standard formalism of QBism is quite vague about which systems actually do fall in the quantum regime, so this prescription is  difficult to actually apply in practice, but I will disregard that worry in this article.}.  
\end{quote}

That is, QBists generally hold that quantum mechanics should be understood differently from other scientific theories  - it does not  describe or representing anything, but rather  it is `a tool decision-making agents are advised to adopt in light of the peculiar uncertainties we find in our world' \citep{fuchs2023qbism}. But nonetheless, we are all  `advised' to use it. That is, the QBists are still committed to the claim that quantum mechanics has some kind of broad epistemic authority. I will understand   this claim about normativity  as follows: 

\begin{quote}
It is possible to give some (partly empirical) reason why agents ought to form and update their beliefs about systems falling in the quantum regime using the mathematical formalism of quantum mechanics.
\end{quote}

 That is, for an agent who is currently unconvinced that she should set her credences in accordance with quantum mechanics, what can  the QBist say to explain to her why she ought to do so? It cannot be the case that no reason at all is on offer, because then anyone could just propose some other formalism for setting and updating credences and it would be just as reasonable to accept that one instead, in which case there would not be anything normative about quantum mechanics - we would simply be licensed to do anything we like. Thus the QBist must be able to give some reason why agents ought to use quantum mechanics  rather than an  alternative. 

 Moreover, this reason must be at least partly empirical in nature. First because there does not seem to exist any a priori argument to the conclusion that we ought to set our credences in accordance with the quantum formalism, and certainly no QBist seems to be presently engaged in looking for one. And second, because the QBists themselves say so: for example, \cite{DeBrotaManuscript-DEBQOL} describes QBism as a `a decision theory shaped by reality,' and  \cite{PhysRevA.110.052205} specifies that it `is tuned to the particular character of the world in which we live' - that is, `the empiricist element of QBism is that if the world were different, the decision theory best adapted to the world would be different.' If this is right, then there must be some feature of our empirical observations which can be interpreted as telling us that quantum mechanics in particular is in fact the decision theory best adapted to our actual world.  
 
 Of course, since the QBist does not understand quantum mechanics as a conventional scientific theory, they might maintain that the way in which the empirical evidence supports QBist quantum mechanics is different from   other scientific theories. So I will not assume anything yet about what kind of empirical reason the QBist might offer  - the point is simply that they owe us some account of the source of the epistemic authority associated with quantum mechanics. 
 
In the remainder of this section I will explain the motivation for these commitments in more detail, but readers who are familiar with QBism and who are already convinced that it is committed to the claims described above could skip to section \ref{dilemma}.

 \subsection{Subjective Quantum States}

 QBism is  inspired by the subjective Bayesian interpretation of probability, which maintains that probabilities are nothing more than the subjective credences of the person assigning them - they do not represent any kind of objective property of the systems with which they are associated \citep{Savage1954-SAVTFO-2,Jeffrey1965-JEFTLO-2}.  
 
 QBism arises from applying this interpretation of probability to the probabilities appearing in the quantum formalism \citep{Caves_2002,fuchs2023qbism,fuchs2025qbismpolishingpoints}. Since quantum mechanics is a probabilistic theory, many of its predictions take the form of probabilities assigned to measurement outcomes, and in accordance with subjective Bayesianism, the QBist maintains that these probabilities are not properties of the relevant quantum systems themselves. They simply correspond to the subjective credences of the observer using the formalism.

This commitment has wide-ranging consequences for how we should think about quantum mechanics. In particular,  the primary function of a quantum state is to predict probabilities for the outcomes of measurements on the relevant system, so  as \cite{2010arXiv1003.5209F} puts it, `if probabilities are personal in the Bayesian sense, then so too must be quantum states.' That is,  when an observer assigns a quantum state to a system, that state is not a description or representation of any  properties of the system itself - the state merely encodes the observer's subjective credences about  future measurement outcomes and nothing else. Thus it is a central element of the QBist position that quantum states never represent any kind of objective, observer-independent fact.

\subsection{Wigner's Friend \label{Wigner}}

Because the QBists are committed to the idea that quantum states are purely subjective, they  maintain that two observers can assign different quantum states to the same quantum system at the same time without either one of them being wrong. And this consequence is not merely incidental -   it is an essential component of the QBist's solution to the Wigner's Friend scenario, which is one of the significant motivations for QBism in the first place \citep{DeBrota_2020}. 

To briefly review, in the Wigner's Friend scenario \citep{Wigner}, Wigner puts his Friend in a closed laboratory, and the Friend performs a measurement  of spin along the $X$ axis on a spin-half quantum system $S$  originally prepared in the state $a | \uparrow \rangle_S + b |\downarrow \rangle_S$, with $| \uparrow \rangle_S$ and $|\downarrow \rangle_S$ representing spin up and down along the $X$ axis. Presumably the Friend will see an  outcome to her measurement,  and standard quantum mechanics predicts  that the system is now in the corresponding state. That is, if the Friend sees the outcome `up', then the state of system $S$ is now $| \uparrow \rangle_S$, whereas if the Friend sees the outcome `down' then the  state of system $S$ is now $| \downarrow \rangle_S$. 

But now imagine Wigner standing outside the closed laboratory and describing this whole interaction between $S$ and Friend using unitary quantum mechanics. Wigner will conclude that  $S$ and Friend are now in the following entangled superposition state: 

\[ \psi_{SF} = a |  \uparrow \rangle_S |  \uparrow \rangle_F + b |\downarrow \rangle_S | \downarrow \rangle_F \]

Here, $| \uparrow \rangle_F$ and $| \downarrow \rangle_F$ are states of the Friend which represent the Friend seeing outcome `up' and seeing outcome `down' respectively.  

It appears that Wigner and the Friend are   assigning incompatible quantum states to the same system at the very same time. For example, suppose  the Friend obtained outcome  `up' for her measurement; thus she now assigns the pure state $  | \uparrow \rangle_S $ to $S$. Whereas  Wigner, regardless of the Friend's outcome, will always assign to $S$ the mixed state $\rho_S = |a|^2 | \uparrow \rangle \langle  \uparrow |_S  + |b|^2 | \downarrow \rangle \langle \downarrow |_S $. These different states are not merely different choices of description, because they encode concretely different predictions for certain  measurements -   the Friend's state predicts that if  another measurement of spin along the $X$ axis is performed on the system $S$ it is guaranteed to produce the outcome `up,' whereas for $|b| > 0$ Wigner's state  predicts that this measurement might not produce the outcome `up.'

This behaviour is  puzzling if we have in mind the standard classical notion of a `state' as an intrinsic, observer-independent description of an individual system.  But the QBist, with their different conception of quantum states, has a straightforward resolution to the paradox \citep{DeBrota_2020}: $|  \uparrow \rangle_S $ encodes the credences that the Friend has or should have about the results of measurements on $S$, whereas $\rho_S$ records the credences that Wigner has or should have about the results of measurements on $S$, and since these are merely subjective credences and don't reflect  any kind of underlying fact, there cannot possibly be a contradiction between them. Thus QBism allows us to maintain that in a scenario such as the Wigner's Friend case, the Friend and Wigner can both apply quantum mechanics in the usual way from their own point of view without either of them being wrong.

\subsection{No limits on subjectivity \label{unrestricted}}

One might at first be tempted to think the possibility of disagreement between the Friend and Wigner about the state of $S$ at a given moment is permissible precisely because this disagreement cannot ever be directly demonstrated. For if Wigner  performs an experiment probing the entanglement between Friend and $S$ in order to verify that they are really in the state  $\psi_{SF}$, this measurement will necessarily erase the records in Friend's brain about the  outcome she observed, so it will never be possible for Wigner to show Friend the result of the measurement in order to prove to her that she was wrong about assigning either the state $|\uparrow \rangle_S$ or  $| \downarrow \rangle_S$. And indeed, a number of putative solutions to the Wigner's Friend paradox do trade on the impossibility of direct verification of the supposed contradiction - for example, Kent's Lorentzian solution to the quantum reality problem works this way \citep{Kent}.

However,  in the QBist case the impossibility of giving a direct demonstration of the disagreement is actually irrelevant, because the QBist is  committed to the possibility of such disagreements not only in special cases like the Wigner's Friend scenario but also in general. For as noted above, it follows from the QBist's commitments that it is \emph{always} possible for any two observers to assign different quantum states to the same system without either of them being wrong, and this is true even in a completely normal situation where we just have two observers in the same lab talking about their observations of a system that they both have access to. 

Moreover, the possibility of disagreement between observers must hold regardless of which particular  quantum states the two observers assign, for if there were an exception for certain kinds of states, that would mean there is  at least \emph{some} content in certain quantum states which is not purely subjective. In particular, one might  be tempted to hypothesize  that it is not permissible for a pair of observers to assign mutually orthogonal quantum states to the same system at the same time, but if that were the case, then   the difference between two mutually orthogonal quantum states of a system $S$ would correspond to some kind of objective, observer-independent fact about the system $S$, and the QBist cannot accept that. 

It is helpful here to compare QBism with other kinds of epistemic interpretations of the quantum state, in the form of $\psi$-epistemic ontological models \citep{Spekkens}. This refers to models where quantum states are somewhat `epistemic' or `subjective,' in the sense that  the choice between assigning the system a quantum state $\psi_1$ or $\psi_2$ is not always dictated wholly by the actual ontic state of the system, but also depends on what information the observer has about how the system was prepared. However,  in a model of this kind the quantum states are not \emph{purely} subjective, because the underlying ontic states do place some constraints on the quantum states. In particular,  it is widely presumed that a viable $\psi$-epistemic view should have the property that if two quantum states $\psi_1$ and $\psi_2$ are mutually orthogonal, then they are never compatible with the same ontic state - there can be no overlap between the sets of ontic states associated with two mutually orthogonal quantum states. This is why  QBism cannot make exceptions to its subjectivity rule even for pairs of mutually orthogonal states, for as soon as we allow that there is some observer-independent fact of the matter about which one out of a pair of mutually orthogonal states ought to be assigned to a given system at a given time, we are in effect collapsing into a standard $\psi$-epistemic view. This would undermine QBism's claim to novelty, and would also be undesirable because it is known that at least the most straightforward kinds of  $\psi$-epistemic approaches are ruled out by the PBR theorem \citep{PBR}.

\section{The Simple Dilemma \label{dilemma}}

Before setting out the simple dilemma for QBism,  let me state clearly  the physical assumptions used in  its formulation.  

I will set out a scenario described in entirely operational  terms, and I will pose a question about what the QBist should say about this operationally-defined scenario. The scenario involves two observers, Alice and Bob, and  the operational description of the scenario does not assume anything about the physical constitution of Alice and Bob, or about how the observers, their measurements or the process of communication should be modelled - we do not need to  assume that any of this can be modelled within quantum mechanics, or indeed that it can be modelled physically at all. The  dilemma appeals only to a very high-level schematic understanding of what measurement and communication must achieve in order to fulfill their epistemic role. 

This proviso is important, because QBists have sometimes suggested that epistemic concerns  about QBism are predicated on trying to model observers or the process of communication within standard quantum mechanics, which QBism forbids. For example, recently \cite{https://doi.org/10.48550/arxiv.2203.16278, Adlam2025-ADLSSF} has raised concerns about empirical incoherence in the context of QBism, and \cite{DeBrotaManuscript-DEBQOL} make the following response: `In the worldview (Adlam) seems to espouse, quantum theory is (meant to be) a direct description of what is happening in the world, and so things like agents and decision makers and the expectations they hold must be derivable from within the theory itself ... To use this as a criticism of QBism is to simply deny what QBism and its research program are about.' 

But this is a misunderstanding. The criterion of empirical coherence imposed by \cite{Adlam2025-ADLSSF} does not insist that \emph{quantum mechanics itself} must furnish a complete account of the measurement process. The criterion simply says that for any interpretation of a scientific theory to be considered internally coherent there must be  a plausible route  toward  some kind of story about how the relevant theory, as the interpretation construes it, could possibly receive support from empirical evidence. There is no expectation that the story must be entirely internal to the theory, and indeed in nearly all realistic cases it is necessary to call on resources outside of the theory proper, e.g. other theories or schematic models of observers. So the worry raised by \cite{Adlam2025-ADLSSF} is not that QBism fails to model measurement within quantum mechanics, but rather that it is unclear that QBism can offer \emph{any} account of how quantum mechanics can receive support from empirical evidence. 

The simple dilemma is designed to pose this question about  the empirical evidence for quantum mechanics in simple, high-level terms without assuming anything about how observers or communication are modelled. This hopefully makes it clear that the epistemic problems faced by QBism cannot be assuaged merely by pressing the point that QBists consider  measurements and observers to fall outside of quantum theory; regardless of how we model measuring devices, or decline to model them at all, still the QBist must have \emph{something} to say about how and why  the empirical evidence  tells us that we are well advised to use the quantum calculus, given a QBist interpretation of it.

\subsection{Comparing Quantum State Assignations \label{comparing}}

 The simple dilemma is based on the following operational scenario: 
 
 \begin{itemize} 
 
 \item  Alice and Bob are collaborators who have a spin-half particle $P$ in their shared laboratory. 
 
 \item Alice has applied quantum mechanics correctly from her point of view and thereby she has come to assign  the particle $P$ a quantum state of spin `up' along the X axis, $| \uparrow \rangle$.
 
 \item Bob has also applied quantum mechanics correctly from his point of view and thereby he has come to assign the particle $P$ a quantum state of spin `down' along the X axis, $| \downarrow \rangle$.
 
 \item Alice performs a measurement of spin along the X axis on particle $P$, and then she tells Bob the result.

 \end{itemize}
 
 According to the QBist commitments set out in section \ref{QBism}, this is a possible state of affairs. Yet in order to ensure that quantum states are purely subjective, the QBist must insist that the result of Alice's observation can never be interpreted as providing evidence that Alice's state assignation was more appropriate than Bob's, or vice versa. 
 
 On the face of it this seems surprising, because we would normally suppose that when Alice and Bob have assigned mutually orthogonal states they can easily check which one of them is right:  according to the standard quantum formalism, the probability to get the result `up' to the measurement described above when the particle $P$ is in the state $| \downarrow \rangle$ is zero, so the standard formalism tells us that if Alice's measurement gets the result `up' then Bob's state assignment is definitely wrong and hence Alice is certainly more likely to be right than him.

Of course it does not follow from this result that Alice is definitely right, because in the standard formalism we must also admit  as a possibility that the correct state of $P$ is neither $| \uparrow \rangle$ nor $| \downarrow \rangle$ but something in between. However, we would usually say that the probability to get the result `up' when the particle $P$ is in the   state $| \psi \rangle$ increases as $| \psi \rangle$ gets closer to $| \uparrow \rangle$, with closeness quantified using the trace distance or some similar measure of distance in Hilbert space  \citep{Nielsen}\footnote{The trace distance for two pure states is defined as $Tr( | \psi \rangle, | \phi \rangle) = \sqrt{1 - |\langle \psi | \phi \rangle |^2 }$, so the states become `closer' according to this measure as $|\langle \psi | \phi \rangle |$ approaches $1$.}. Thus   after seeing the result `up,' ordinary Bayesian updating will lead us to conclude that the state of $P$ prior to the measurement was probably closer to $| \uparrow \rangle$ than to $| \downarrow \rangle$. Specifically, the probability that the pre-measurement state was the pure state $|\phi \rangle$, conditional on seeing the outcome `up,' is given by: 

\[ p( \phi | \uparrow) = \frac{| \langle \uparrow | \phi \rangle|^2 M(\phi) }{1/2} \]

Here $M(\phi)$ is the probability or measure attached to the state $\phi$ prior to learning the measurement result, assuming the pre-measurement state is drawn uniformly at random from the space of possible pure states of $P$. Commonly the Haar measure is used for this \citep{Mele_2024}. Since the number of possible states is infinite, to obtain a finite value for this expression we would need to integrate over some small finite region of the Hilbert space. It can be seen that the probability increases as $| \langle \uparrow | \phi \rangle|$ gets larger, so states closer to $|\uparrow \rangle$ are deemed more likely after updating.

So   if Alice obtains the result `up,'  standard  methods of empirical reasoning will lead us to conclude that Bob is definitely wrong and that Alice's state assignation was probably closer than Bob's to the true state of $P$ before the measurement, as measured by the trace distance. But given the commitments set out in section \ref{QBism}, the QBist cannot allow that such a procedure actually counts as vindicating Alice in this way - so what should the QBist say about this experiment?

 The following four cases exhaust the logical space of possible answers. As we will see later, for most of these possibilities there is some textual evidence that QBists might be inclined to advocate it, so given the state of the current literature it is not obvious which response the QBists intend. 

\begin{itemize}

\item  \textbf{ The result is `up' for both Alice and Bob, or the result is `down' for both Alice and Bob  (no past-oriented updating)}

\vspace{2mm}
 
 For definiteness, consider the case  where Alice sees the result `up,' and when she talks to Bob he hears her saying that the result is `up.'  As described above,  if Alice and Bob are following the usual methods of empirical reasoning they will then conclude that Bob is definitely wrong and that Alice's state assignation was probably closer to the true state than Bob's.

But QBism cannot accept such a conclusion. So if this is the answer to the simple dilemma,  the QBist must insist that the fact that the result is `up' does not tell us anything about what the quantum state of $P$ was before Alice's measurement. Thus in this approach, the QBist appears to be committed to saying that we are simply not able to use measurement results to make inferences about past states at all. I will discuss the epistemic difficulties that result from this approach in section \ref{nopastoriented}.

The case where both Alice and Bob see the result `down' is precisely analogous and encounters the same difficulties, so I will not discuss it separately here.

\vspace{2mm} 
\item  \textbf{The result is `up' for Alice and `down' for Bob, or the result is `down' for Alice  and `up' for Bob  (no communication)}

\vspace{2mm}

First consider the case where the result is `up' for Alice and `down' for Bob. That is,   Alice sees the result `up,' but when she utters the words `The result was up' to Bob, he somehow hears the words `The result was down' instead.  Similarly, when Alice looks at the dial she sees the needle pointing to `up,' and yet when she shows the dial to Bob he sees it pointing to `down.'

If this is the  QBist answer to the simple dilemma, it appears that the QBist is committed to saying that Alice cannot reliably succeed in communicating her outcome to Bob. Moreover, since this result must apply for any method of communication whatsoever, the QBist has to insist that in general our methods of communication are unable to reliably communicate information about quantum measurement outcomes. I will discuss the epistemic difficulties that result from this approach in section \ref{nocommunication}.

The case where the result is `down' for Alice and `up' for Bob is logically possible but quite unappealing because it involves both Alice and Bob seeing a result which would normally be considered incompatible with their own assigned state, while also at the same time being unable to communicate their result. Thus it incurs all the problems of the no past-oriented updating option and the no communication option combined, so I will not discuss it separately here.

\vspace{2mm} 
\item  \textbf{The result is something other than `up' or `down' for at least one of Alice and Bob (impossible outcomes)}

\vspace{2mm}

According to the quantum formalism, the probability to get a result other than `up' or `down' in a measurement of spin along the X axis of a spin-half particle is zero. Thus in the course of ordinary empirical reasoning, if we obtain a result other than `up' or `down' for such a measurement, we would conclude that quantum mechanics has been empirically falsified.

Of course in practice nobody would accept that quantum mechanics has been falsified on the basis of a single experiment, but let us suppose that the result can be robustly reproduced and we are thoroughly convinced that the measurement is being performed correctly. In that case, under ordinary circumstances we would say that quantum mechanics has been empirically falsified. 

But QBism is an interpretation of quantum mechanics which does not add to or change the quantum formalism. So if this is the QBist answer to the simple dilemma, the QBist must  maintain that this observation does not actually count as an empirical falsification of quantum mechanics, since otherwise they would be committed to the inevitability of a direct empirical falsification of their own view.

Consequently, a QBist of this kind is apparently committed to saying that we are simply not able to use measurement results to make any inferences about the structure of the quantum formalism. I will discuss the difficulties that result from this approach in section \ref{impossibleoutcomes}.

\vspace{2mm} 
\item  \textbf{The scenario laid out above is not possible, and/or it is impossible to state in a non-relative way what happens in this scenario (no comparison)}

\vspace{2mm} 

A final possibility is to say that the operational scenario described above is not possible according to QBism.

However, the ways in which this can be done are quite limited. We have established already that QBism allows two observers to assign mutually orthogonal states to the same system at the same time, so the scenario can't be ruled out on those grounds. Meanwhile  the operational part of the scenario - Alice performing a measurement and telling Bob her result -  is so simple that it seems inconceivable to say that such a procedure is not possible. 

Is there any other option? Well, one possibility is to make the whole story   \emph{more} subjective. In particular, some relational approaches to quantum mechanics maintain that not only is it the case that each observer has a distinct perspective with their own set of `relative facts,' it is not even meaningful to make comparisons between descriptions stated relative to different observers, because there exists no neutral third-person perspective from which such a description could be given \citep{pittphilsci19664}. Recent presentations of QBism have sometimes seemed to be heading in this direction, so for example \cite{DeBrotaManuscript-DEBQOL} emphasizes that `QBism does not assume that we are entitled to take up a view from nowhere.' 

Thus perhaps the QBist might maintain the scenario described above is not possible because there is no third-person point of view from which we can specify that Alice assigns the state $| \uparrow \rangle$ and Bob assigns the state $| \downarrow \rangle$ or say what their outcomes look like in comparison to each other - we simply cannot make any statements about the relation between Alice and Bob at all.
 
However, this leads to similar problems as in the case   where Alice and Bob see different outcomes: if this is the appropriate QBist answer to the simple dilemma, it again follows that the QBist is  committed to the claim that our methods of communication are unable to reliably communicate information about quantum measurement outcomes. I will discuss the epistemic difficulties that result from this approach in section \ref{nocomparison}.

\end{itemize}

\section{No Past Oriented Updating \label{nopastoriented}}

The No Past Oriented Updating approach  subsumes the case where both parties see the result `up' and also the case where both parties see the result `down.' For clarity I will focus on the former. In this case, both parties witness an outcome that would usually be taken to prove Bob wrong and to provide evidence in favour of the proposition that Alice's state assignment was closer to the correct one than Bob's, but the QBist must deny that the outcome can actually be understood in such a way.

Here it is helpful to   distinguish two different types of belief-updating that one might do in response to seeing a measurement result.  Suppose that I am given a spin-half quantum system in an unknown state, and I perform a measurement of spin along the $X$ axis, and I get the result `up.' In the standard quantum mechanical formalism we would  say that I can now update my beliefs about both the future and the past, in  the following ways:

 \begin{itemize}
 \item \textbf{Future-oriented state updating:} I update my credences about the current state of the system, assigning credence $1$ to the state $| \uparrow \rangle$, and on the basis of this I also update my credences about the results of possible future measurements on this system. 
 
\item \textbf{Past-oriented state updating:}  Using the Bayesian updating formula given above, I update my credences about  the quantum state of the system prior to my measurement,   assigning higher credence to states close to $| \uparrow \rangle$ and lower credence to states further away. 

\end{itemize}

The QBist has no problem with future-oriented state updating. Indeed,  it has often been argued  that the quantum-mechanical `wavefunction collapse' describing the change of state that occurs upon measurement of a system looks a lot like Bayesian updating of the agent's credences about future measurement outcomes, and this is actually one of  the main motivations for the QBist picture \citep{57534d49-4064-389d-a458-b9f8a623cba6}, so the QBist will certainly agree that agents are permitted to  do future-oriented state updating, provided that the `state' itself is not taken too literally and the focus is primarily on credences about future measurement outcomes.

    However, past-oriented state updating is more problematic. For if the QBists answer  the simple dilemma by stipulating that Alice and Bob may not use  the result of Alice's measurement to draw any conclusion about the state of $P$  before it was measured, then they  seem to be committed to the claim that  past-oriented state updating is not permitted, since otherwise it would certainly be permitted in this very straightforward case. 

This offers clarity on the nature of the `subjectivity' associated with quantum states in this version of QBism. If the result of a measurement cannot ever be regarded as proving a previous state assignation wrong, we must maintain that quantum states do not describe, predict or represent anything at all - \emph{not even measurement outcomes.}  This is important, because there is  a common misreading of the QBist view which sees it as merely a form of operationalism, i.e.  simply a pragmatic approach according to which quantum mechanics predicts  measurement outcomes without describing or representing any underlying mechanism responsible for those outcomes. But in the version of QBism which forbids past-oriented state updating, this operationalist reading is  not right: in order to make this approach  work we must say that quantum states do not describe  or represent anything at all,  whether observable or unobservable. They merely represent subjective confidences on the part of the person who assigns them, and have nothing whatsoever to do with what has been observed in the past or what is likely to be observed in the future. This version of QBism is therefore significantly more radical than a merely operationalist or pragmatist reading of the formalism.

\subsection{Subjective quantum states and the past}
 
In some ways, the denial of past-oriented state updating seems quite natural and appealing for the QBist. For if we take seriously the idea that quantum states are merely an encoding of  subjective credences and nothing else, then after a measurement has been performed at time $t$,   there cannot possibly be a fact of the matter about which quantum state it would have been better to have assigned at time $t$.  \cite{Caves_2002qff} emphasize this very point: `what can the term “unknown quantum state” mean?  ...  If quantum states, by their very definition, are states of knowledge and not states of nature, then the state is known by someone—at the very least, by the describer himself.' That is, given the QBist's commitments, it seems nonsensical to suppose that  a system had a fixed `unknown' quantum state in the past that we could retrospectively update our credences about. 

Consequently,  the QBist probably has to say that if I look at a measurement result on a system $S$ and  use it to update my credences about what the state of $S$ was before the measurement, I can only be updating my credences over \emph{my own past credence distributions} about the system $S$. But using the outcome of a measurement to update one's credences about one's own past credences seems to make little sense. After all,  within standard Bayesianism  it is assumed that agents have certain knowledge of their own credences both at current times and past times \citep{Hedden2015-HEDTR,ZendejasMedina2023-ZENJAP}, so it is hard to understand why anyone would ever need to update their credences about what their own past credences were. 

Of course we could always relax the assumption that agents have certain knowledge of their own past credences, or alternatively we could try to interpret past-oriented state updating as involving an update of  one's credences about someone else's past credences. Still, it is very unclear how the result of a measurement on a quantum system could possibly provide meaningful information   about anyone's past credences, since ex hypothesi these credences are purely subjective and thus do not stand in any systematic relation with the actual result of the measurement. In particular,  there is no reason  to suppose that the credences someone had before the measurement were likely to have assigned a high probability to the outcome that has actually occurred, so the usual formula for past-oriented state updating given in section \ref{dilemma} would not make sense on this interpretation. Consequently it seems most straightforward for the QBist to simply maintain that past-oriented state updating is not permissible, thus explaining why Alice's measurement result cannot prove Bob wrong.

 \subsection{Evidence  for quantum mechanics}

However, I will now argue that denying the possibility of past-oriented state updating  raises difficult questions about  the nature of the evidence for quantum mechanics.  Some care is required here, because as noted above, QBists hold that the quantum formalism is purely normative and thus the QBist might reasonably maintain  that the evidence for quantum mechanics should   be interpreted differently from the evidence for more conventional scientific theories.  However, as argued in section \ref{QBism}, it does seem to follow from the QBist's central commitments that they must be able to provide   \emph{some} kind of reason to justify why agents ought to use the calculus of quantum mechanics, and that this reason must be at least partly empirical in nature.

Moreover, presumably the empirical reason for using quantum mechanics must have at least something to do with the empirical experiments that scientists have actually used to arrive at quantum mechanics. For if these experiments are not part of the reason why we should use quantum mechanics,  then there will be an obligation to explain how it is that these experiments managed to lead us to exactly the right quantum calculus even though they are actually irrelevant to the reason we ought to use that calculus, and a coincidence on this scale does not seem plausible. So the QBist will need to find some way of explaining why \emph{the actual experiments used to arrive at quantum mechanics} still provide support for quantum mechanics upon the QBist construal of the formalism. And the problem we then face is that the usual route by which the evidence from these experiments is understood to support quantum mechanics appears to require past-oriented state updating, so there is an outstanding question about how the QBist can continue to interpret such experiments as providing meaningful empirical support for the theory.

 For example, consider how we would usually analyse the double slit experiment \citep{Catani_2023}. When this experiment is performed, the experimenter sends many particles through the slits, producing a distribution of particle arrival positions on the screen. The standard quantum formalism tells us that the particle positions are selected at random in accordance with the probability distribution arising from the position wavefunction at the end of the experiment, so each new arrival provides a new piece of data about that final position wavefunction. Therefore the experimenter can use the measurement outcomes to perform past-oriented state updating  about the final position wavefunction, and over many repetitions her credences  eventually become  strongly concentrated on a single position wavefunction.

Then of course, having learned the final position wavefunction, the experimenter can go on to use the experiment to provide evidence for   the quantum formalism. Since she knows the quantum  state in which the particles were prepared at the beginning of the experiment, she can compare this to the final position wavefunction and make a determination of the evolution that each particle undergoes during the experiment - for example, she  can determine that when a particle is given the option of passing through either slit, it evolves unitarily into a superposition of `going through the left slit' and `going through the right slit.' 

Furthermore, as shown by \cite{Catani_2023}, we need  all of the quantitative information in the whole probability distribution defined by the final state if we want to use this experiment as evidence to support quantum mechanics proper - vague observations of qualitative phenomena such as interference are not enough. So the way in which this experiment provides experimental support for quantum mechanics seems to require  the full mathematical formalism of past-oriented state updating.

 By contrast, the QBist who denies past-oriented state updating apparently cannot allow any of this. Such a QBist cannot use particle arrival positions  to infer anything about what the position wavefunction was like before the particles hit the screen, and yet without learning the final particle wavefunction we will not be able to draw any conclusions  about the evolution that systems typically undergo during a double slit experiment, or indeed about any other feature of the experiment relevant to the quantum formalism.

This  issue is well-illustrated by  the QBist literature on tomography, which  refers to a scenario in which an experimentalist is given a black box device which produces systems in a certain fixed `unknown quantum state' and is tasked with  performing measurements on these systems in order to figure out what the unknown state is \citep{Nielsen}. As noted above,  the notion of `unknown quantum state' doesn't really make sense for QBists, so \cite{Caves_2002qff} suggests that for the QBist  tomography  simply involves the experimentalist judging that the ensemble of systems produced by the black box are observationally equivalent, which leads to the assignation of a permutationally invariant state across the ensemble. The quantum de Finetti theorem may then be invoked to show that `the experimenter can act as if his state of knowledge $\rho(N)$ comes about because he knows there is a ``man in the box,” hidden from view, repeatedly preparing the same state $\rho$'  \citep{Caves_2002qff}. 

Replacing the black box with the double slit experiment, then, presumably the same must hold: according to the QBist there is not really any `unknown quantum state' at the end of the experiment; it is simply the case that we can sometimes act as if there is. So it makes no sense to use the particle arrival positions to try to infer something about what state is \emph{actually} being produced by the experiment, or to learn about what is really going on inside the `black box,' i.e. in the course of the experiment. Though we might sometimes behave as if we are doing some kind of state updating, we cannot actually use the experiment to answer questions about what is going on during the experiment because these are not even  meaningful questions on the QBist view, and so it is quite unclcear what we actually learn from the experiment or what is the point of doing experiments at all in a QBist picture. 

Of course, the QBist who denies past-oriented state updating will still allow the experimenter to do \emph{future}-oriented state updating. That is, on any given run of the double slit experiment using a specific particle $P$, the experimenter learns where that  particle $P$ is at the end of the experiment and thus (assuming $P$ is not destroyed by the collision with the screen) they can update the state assigned to that one specific particle, thereby also updating their credences about  what would  happen if that very particle were immediately measured again. 

But all of those credences  apply only to the one particle $P$ which has been measured. Future-oriented state updating by itself does not allow us to learn anything about what happened in the course of the experiment which has just been completed, nor about  what is likely to happen to similarly prepared particles in other such experiments. So future-oriented state updating on its own cannot possibly support the kind of generalizations that are needed to provide empirical support for  a scientific theory. 

\subsection{The ontology of the quantum state}

One might at first be worried about the suggestion that the interpretation of quantum experiments depends on past-oriented state updating, because that sounds as if it presupposes that the quantum state is an   an element of reality, whereas many interpretations of the theory deny that it is.

However, past-oriented state updating can be understood on a wholly empirical level without making any assumptions about the ontology of the quantum state. The primary function of quantum states is to encode probabilities for  measurement outcomes, so past-oriented state updating can be understood as a process of adjusting our credences about which quantum states would have made better predictions at various  points in the past, without any commitment to the `reality' or otherwise of those states. Thus past-oriented state updating  always makes sense long as there is some fact of the matter about which probability distribution over measurement outcomes would have been most accurate at some past time; this is true in nearly every interpretation of quantum mechanics other than QBism, and it is also true for most kinds of operationalists and empiricists\footnote{Some interpretations posit that these probability distributions are relativized to observers \citep{https://doi.org/10.48550/arxiv.1801.09307, brukner2015quantum, demopoulos2012generalized,Janas2021-JANUQR, 1996cr,pittphilsci19664}, but  relational approaches still generally agree that for a given observer, there is a fact of the matter about what would have been the most accurate probabilities for that  observer to assign at a given time.}.
 
For example, consider how this works in a  $\psi$-epistemic model, as introduced in section \ref{unrestricted}. In  such a model quantum states are not ontological, but we can still make sense of past-oriented state updating because there is always an underlying ontic state which grounds objective facts about the actual probabilities for various measurement outcomes at a given time. Thus for a given experimental procedure,  there will be an objective matter of fact about the distribution of ontic states produced by this procedure over many repetitions, and  consequently there will be an objective matter of fact about which quantum state best characterizes the empirically observable probability distribution over measurement outcomes that has resulted from this experimental procedure in past experiments. That is, although there is no fact of the matter about the true quantum state of an individual system  observed at any one time, there is still an objective fact of the matter about which quantum state best describes  the result of performing a particular experimental procedure, and  past-oriented state updating can be understood as updating our credences about what that quantum state is; no assumptions about the ontology of such a state are necessary to make sense of such updating.

\subsection{Do we need past-oriented state updating?}

Presumably a QBist who denies past-oriented updating will need to make an argument to show that as a matter of fact past-oriented state updating is not really needed for the interpretation of quantum-mechanical experiments. Let us consider a few different ways in which they might try to argue this point.

\subsubsection{Skip to the inductive step \label{skip}}

Probably the most natural approach for the QBist is  to maintain that the interpretation of quantum mechanical measurement results only requires future-oriented updating and not past-oriented updating. After all, in the end we ultimately want to use our theories to form expectations about the future,  so perhaps we can just skip thinking about the past and go straight to updating our credences about the results of future measurements.

This seems to be what is implicitly suggested by the QBist literature on the use of the quantum de Finetti theorem in tomography and similar procedures. In particular, \cite{Caves_2002qff} seem to say something of this kind in their discussion of quantum state tomography - they note that the quantum de Finetti theorem allows us to act in some ways as if we are updating our credences about the past states produced by the black box, but really `It is not about uncovering some ``unknown state of nature,” but rather about the various observers’ coming to agreement over future probabilistic predictions.' 
 
That is, one might think that before performing induction we must first use past-oriented state updating to arrive at a description of the processes, transformations and evolutions that took place in various past experiments, in order that we can then inductively infer that similar transformations and evolutions will take place in future experiments, whereupon we can update our credences about the results of those future experiments.  But the QBist could perhaps maintain that in actual fact we should go directly to the inductive step - the process of  looking for a theoretical description that accommodates  past experimental results is just a tool to inform our inductive inferences, rather than an attempt to say anything about what actually happened in the past. In that case, perhaps all the conclusions we might have drawn using past-oriented state updating can be directly translated into credences about what will happen in future experiments of the same type.  

 Now, there are various worries one might have about how this approach affects scientific realism and general scientific methodology, but for the moment let us simply grant  that it is possible to formulate a coherent view of scientific confirmation based entirely on future-oriented inductive updating. The problem for  the QBist is that insofar as this can be made to work, it seems to make the QBist's assertion of the `subjectivity' of quantum states into nothing more than a linguistic trick. 
 
 Returning to the original setup with Alice and Bob assigning mutually orthogonal states to particle $P$, if we disallow  past-oriented state updating then strictly speaking the result of Alice's measurement cannot prove either Alice or Bob wrong about the state prior to the measurement, simply because once that state has been relegated to the past it is outside of their credences altogether. However, as the QBists themselves emphasize, the quantum de Finetti theorem `guarantees that for two independent observers ... the outcomes of a sufficiently informative set of measurements will force a convergence in their state assignments for the remaining systems' \citep{Caves_2002qff}. So for example, if Alice and Bob repeat this procedure many times and the result is `up' every time, then eventually Alice and Bob will converge on a credence distribution which will exactly match the credences that Alice had before the measurement, and which will be very different from the credences that Bob had before the measurement. 
 
 And at this point, it is unclear what meaning there is in insisting that neither Alice nor Bob was really `right' -  clearly Alice was right in every way that matters! It simply does not seem true under these circumstances to say that  quantum states are entirely subjective and both Alice's state and Bob's state are equally valid: we have given a compelling empirical demonstration, one that both Alice and Bob can share and agree on, that Alice's state was the right one all along. That is, Alice's state was right not because it matches  some objective ontological quantum state for a particular system at a single time, but because everyone can see that it matches the observed distribution of measurement outcomes obtained from experiments of this type. 

 Of course the QBist can simply stipulate that saying that Alice was `right' about the past state is not the appropriate way to talk about this state of affairs in the QBist context. But whether or not we are allowed to use that specific language  is not really important here - the key point is that if everyone can come to agree that for a certain kind of experimental setup Alice's state $\psi_A$   would have made the best predictions in the past  and is the right state to use in the future, then we have shown that is possible to able to arrive at intersubjectively compelling comparative statements about which quantum states are more appropriate for certain quantum systems,  and thus it is demonstrably the case that these state assignments  have some objective content. So if the QBist really wants to maintain that quantum states are purely subjective, then they  cannot allow this kind of intersubjective convergence on credences about future experiments.  

Moreover, a version of QBism which allows everyone to come to agreement on \emph{all} of the standard quantum predictions for future experiments would seem to make the supposed subjectivity of quantum states too weak to play any of the roles the QBist wants it to. In particular,  if we just translate the \emph{whole} content of the quantum formalism into credences about future measurement outcomes, contradictions such as the Wigner's Friend paradox will come back in full force at the level of each agent's credences.   

For example, imagine that Wigner and the Friend have done many experiments and performed future-oriented inductive updating such that now all of their credences for the results of future experiments exactly match the predictions of standard quantum mechanics. Then in the Wigner's Friend scenario, suppose that  after the Friend's has performed the initial measurement on $S$ of spin along the $X$ axis, Wigner is going to perform a measurement checking to see if the Friend and $S$ are entangled. Using inductive inference based on the theoretical description involving state update upon measurement, he will assign credence $0$ to the proposition that he detects entanglement. But using inductive inference based on the theoretical description which models a joint unitary evolution of the Friend and $S$ together,  he will assign credence $1$ to the proposition that he finds entanglement. So Wigner now seems to have arrived at a contradiction \emph{within his own credences}. 

This is obviously problematic, not least because it means that Wigner's credences violate the axioms of probability, and even the QBists still want to maintain the axioms of probability - they are, indeed, the only synchronic constraint on credences recognised within subjective Bayesianism \citep{sep-epistemology-bayesian}.  To avoid this contradiction  we would have to insist that only one of these two inferences above is permissible. Presumably the QBist would want to forbid the first inference, on the grounds that Wigner should apply a state update only when he himself performs a measurement, but it is not clear where this restriction comes from given that he can certainly learn by talking to other observers that the state update rule works for them just as well as it works for him. So the QBists need to do more  here to explain and justify  exactly which inductive inferences are licenced on their view, otherwise they will simply end up reproducing all the problems they intended to avoid.

 So overall, simply translating  past-oriented updating directly into an  inductive step does not look like it will lead to a viable version of QBism - we still need some further  restrictions  to arrive at a full solution to the simple dilemma, and they will need to be clear, concrete, and not ad hoc. Perhaps the most natural way to solve the problems I have just described is  to say that in fact observers cannot reliably find out what other observers have really observed, so there will never be any genuinely intersubjective convergence on credences about future experiments, but in this case we are just taking the  No Communication response and thus we will end up with the problems discussed in section \ref{nocommunication} instead, so I defer further discussion until that section.

\subsubsection{Process updating rather than state updating}

Another possible loophole for the QBist would be to maintain that past-oriented state updating is forbidden but past-oriented \emph{process} updating is still allowed. That is, perhaps  we are allowed to perform a set of experiments, perform some kind of past-oriented  updating in which we seek to arrive at a description not of the specific states but rather simply the unitary transformation implemented by these experiments, and then perform future-oriented inductive updating in order to draw general conclusions about the results of future experiments without ever saying anything about the specific states realised in past experiments.

But it is quite unclear how we could possibly hope to do past-oriented process updating without doing some past-oriented state updating, for the quantum formalism  does not allow us to measure transformations or dynamics directly: the result  of a measurement at time $t$ depends only on the quantum state $\psi$ at $t$, not the dynamics that preceded $\psi$, so  there simply is not any possible way of learning what  transformation has occurred in a given experiment other than by knowing the state at the beginning of the experiment and then using measurements to determine what state has been produced at the end of the experiment. 

And in any case,  this is apparently not the route the QBists want to take, for recent QBist work maintains that processes and dynamics are  subjective too: \cite{PhysRevA.110.052205} argues that `Dynamics is a judgment an agent makes for how she intends to update her quantum states over time' and \cite{fuchs2023qbism} describes how
`first the quantum state fell as a potential element of reality, then more surprisingly the operators used to describe quantum measurements, and then perhaps even shockingly Hamiltonians and unitary operators.' So the QBist who denies past-oriented state updating would presumably not want to accept past-oriented process updating either.

 \subsubsection{Limited normative core}

Since the QBist has declared so many elements of the quantum formalism to be purely subjective, and purely subjective elements of a theory do not need empirical confirmation, a further  option would be to try to define the non-subjective, normative core of quantum mechanics in such a limited way that it includes only things which can be empirically confirmed without  past-oriented state updating. 

So then, which parts of quantum theory \emph{does} the QBist consider to belong to the central core that is normative for everyone?  Here is one example from a recent presentation: `There must exist a set of Kraus operators to take the initial state assignment to an updated state ... In other words, the form of the state change rule is part of quantum theory's normative structure' \citep{debrota2024quantumdynamicshappenspaper}. So it seems that we must, at the very least, be able to provide some empirical support for the state update rule.

Yet even if state update  is the \emph{only} aspect of the theory that requires empirical support, it still seems that we need past-oriented state updating or something equivalent  to make this work. For in order to demonstrate empirically that a given state change rule is appropriate, we need to exhibit an experiment where the state is known to be $\psi_1$ at $t_1$ before a measurement and $\psi_2$ at $t_2$ after the measurement, so we can show that the transition from $t_1$ to $t_2$ obeys the state update rule (and then we need to repeat this for many different cases to show that the rule works in general).  But in order to know that the state is $\psi_1$ at $t_1$ we need to learn that the preparation performed before the measurement produces a certain state $\psi_1$, and this requires that we perform the relevant preparation multiple times and measure the result and perform past-oriented state updating. Similarly, in order to to know that the state is $\psi_2$ at time $t_2$   we must do another measurement $M_2$ after $t_2$ and use that  to infer what the state was before the measurement $M_2$, which requires further past-oriented state updating. So past-oriented state updating  seems essential here: it is utterly obscure how we could ever have figured out that the state update during a measurement must be represented by a set of Kraus operators if we are never allowed to draw any conclusions about what the state of any system was before it was measured. 

More generally, it simply seems very difficult to think of any substantive aspect of quantum mechanics which could be understood as receiving empirical support without either past-oriented state updating or its direct translation into future-oriented inductive updating as described in section \ref{skip}, and thus getting rid of this kind of updating while maintaining that there is something normative about quantum theory seems unworkable. 

\subsubsection{Just overall success}

The final option for the QBist is to give up entirely on using experiments to test any individual aspect of the quantum formalism, and instead simply maintain that we should use the formalism because historically it appears that something about the formalism - no one knows what! -   leads to success. For example, \cite{fuchs2023qbism} seems to suggest such a route, noting that `History has shown that the rigorous use of the quantum formalism enables an agent to make more successful gambles in navigating the world than he would have otherwise.' 

However, this is puzzling because the `use of the quantum formalism' that has been successful in the past  includes much more than the QBist account permits. Suppose I am placing bets on where the particle will arrive at the end of the double slit experiment, but because I think quantum states are purely subjective I ignore all the details of the experiment and I just pick a random position wavefunction to describe the final position of the wavefunction, using that to make my prediction. Here I am obeying the QBist dictates by using the quantum formalism to represent my beliefs, but obviously I will not make successful gambles this way! If the QBist is telling us that we should use the quantum formalism because it has previously led to  successful gambles, then they need to include in their prescription all of the elements that have previously been required to make these successful gambles, which in the vast majority of cases includes a specification of which particular quantum state should be assigned in a given experimental situation. 

Additionally, this approach seems to simply throw away everything we actually know about why the quantum formalism leads to successful gambles. For example, I can in fact test the quantum state update rule as described above, by  preparing a particle in some fixed state then performing a   measurement and then measuring it again to determine the state   after the measurement. I will find that the state update rule is obeyed, and this is exactly why using the state update rule leads to successful gambles -  because that rule does in fact correctly describe the way in which the observable, empirically verifiable probability distributions described by quantum states change during measurements. So it does not seem true to say that the only thing we know is that overall the quantum formalism is successful. We might not have a clear understanding of the ontological underpinnings of its success, but we understand in significant detail why the \emph{operational formalism} is successful, via the kinds of empirical verifications of observable probability distributions that this flavour of QBist wants to reject. So it seems challenging to match this kind of QBist approach up with the reality of the way the evidence for quantum mechanics works.

\section{No Communication \label{nocommunication}}

If we decide that the difficulties that arise from denying past-oriented state updating are too great, the main alternative is the No Communication approach, which subsumes the case where Alice sees the result `up' and Bob sees the result `down,' and also the case where Alice sees the result down and Bob sees the result up.  In these cases, Alice sees one result but when she attempts to tell Bob about this result he hears something different from what she intended to say. I will focus here on the case where Alice sees `up' and Bob sees `down,' since it poses fewer problems and thus there is more hope that the QBist can make it work.

While allowing this kind of radical incompatibility between observations made by different observers may seem like quite an extreme response to the simple dilemma, there do seem to be some authors who interpret QBism this way - for example, \cite{pittphilsci19354} maintains that due to the personalist features of QBism, `strictly speaking, two agents observing the same measurement will not have the same experience' and meanwhile \cite{fuchs2023qbism} maintains that `a measurement outcome is personal to the agent doing the measurement.'

The No Communication response to the simple dilemma results in a formulation of QBism  distinct from the previous one, since it  involves a  different notion of `subjectivity' for quantum states. In this picture,  Alice's quantum states really do describe observed measurement outcomes as Alice perceives them, and Bob's quantum states really do describe observed measurement outcomes as Bob perceives them, so the usual connection between states and observed outcomes is in some sense preserved. But  Alice's measurement outcome as experienced by Alice is different from Alice's measurement outcome as experienced by Bob, so now the subjectivity is in the outcomes themselves  rather than merely the states. This version of QBism   falls in line with various relational approaches to quantum mechanics which understand quantum measurement outcomes as  relativized to observers \citep{https://doi.org/10.48550/arxiv.1801.09307, brukner2015quantum, demopoulos2012generalized,Janas2021-JANUQR, 1996cr,pittphilsci19664}.

Now one might initially wonder how this can be considered a form of QBism, given the QBist insistence that quantum states do not play a representative or descriptive role. However, if we think of measurement outcomes as involving some kind of  purely subjective personal experience, as Fuchs seems to suggest in the quote above, then we can perhaps say that these outcomes do not correspond to any physical thing which could be described or represented; so even though Alice's quantum state does in some sense  correspond to her observed outcomes, it does not `represent' them because there is nothing concrete there to be represented. Therefore a QBist of this kind  potentially still has grounds to maintain that quantum states do not play a representative role.

In this case, the individual observers seem  better off with regard to empirical confirmation as compared to the previous version of QBism, since each individual observer can do past-oriented state updating and thus gather  empirical evidence to support the conclusion that quantum mechanics provides a good characterization of her own observations\footnote{Modulo possible worries about personal identity and continuity over time \citep{https://doi.org/10.48550/arxiv.2203.16278} - if observers are individuated in a way which entails that they do not generally persist as the `same' observer with the same relative facts for a long time, then an observer might never have time to gather enough data within their own perspective to properly support the normativity of quantum mechanics. I will put this issue aside in this paper.}, in order to arrive at the conclusion that quantum mechanics is normative for her personally.

\subsection{Communicating measurement results}

However, there is a  tradeoff: in the No Communication version of QBism the individual observers are no longer able to tell one another anything about their measurement results, which appears to undermine standard assumptions about intersubjectivity in science. 

It is important to emphasize that if the QBists choose the No Communication response to the simple dilemma, then they themselves have explicitly committed to formulating their theory in this `solipsistic' way which forbids communication between observers. This is not a misinterpretation that is being foisted on QBists by outsiders; it is a commitment that the QBist has personally chosen to take on, if they are going down the No Communication route. Of course the QBist does not have to go down this route, since they could choose the No Past-Oriented Updating Route instead, but if they do adopt the No Communication approach they will have to accept the consequences of this choice. In particular, as we will discuss further in section \ref{analysis}, the QBist cannot take this route and then just maintain that they have no problem with communication because they are committed to some philosophical principle which maintains the existence of a shared social world, because insofar as their understanding of this principle implies that it is possible for observers to communicate their observations, then being committed to it would rule out taking the No Communication route. 

It is evident that the No Communication route leads to some prima facie difficulties for epistemology, as discussed in  detail in \cite{https://doi.org/10.48550/arxiv.2203.16278, Adlam2025-ADLSSF}. The consequences can be divided into two classes:  worries about the undermining of scientific practice in general, and worries about incoherence of quantum mechanics and QBism specifically.   

With regard to scientific practice, activities such as sharing results, critiquing conclusions, reproducing experiments and converging on conclusions clearly play an important role in the epistemology of science. Indeed, it has been argued that these kinds of social practices are the origin of the normativity of  scientific knowledge, elevating it above individual judgements and personal opinions \citep{longino1990science,0ae17d89-429d-3cc5-b39c-e1ab3a14fe48,van2008scientific}. If no one can ever actually share any of their observations, or  observations belonging to a certain class are sectioned off and unshareable,  many of these practices will surely be undermined and thus the normativity of scientific knowledge will be at risk. This is clearly a problem for the QBist since they are committed to preserving the normativity of quantum mechanics - as \cite{Steinpc} puts it, `if quantum mechanics implies solipsism then it must be self-contradictory, since manifestly no person could have discovered it alone!' 

With regard to incoherence, recall that as discussed in section \ref{QBism}, QBism is committed to the claim that quantum mechanics is normative in a universal way - that is, it provides normative guidance for \emph{all} observers, not merely one. But within the No Communication approach the reasons  an observer has for thinking that quantum mechanics has normative force for the description of her own observations cannot possibly give her any reason to believe that it has normative force for anyone else, because ex hypothesi she cannot ever learn whether anyone else's observations are well characterized by quantum mechanics. So although it could still be true in such a world that as a matter of fact quantum mechanics is a good  guide for everyone, no individual observer could ever have reason to \emph{believe} that it is, and consequently no individual observer could ever have reason to believe that the version of quantum mechanics promulgated by the QBists is right. So this version of QBism looks straightforwardly self-undermining.

\subsection{Responses}

Let us now consider a few responses that the QBist might make to these worries. 

\subsubsection{Only higher-level communication}

A natural first response for the QBist is to say that just because we cannot communicate quantum measurement outcomes to one another, it doesn't follow that we cannot communicate about other things, so this need not undermine social practices in general.

For example, the QBist might concede  that if Alice and Bob do the double slit experiment together Alice will not be able to tell Bob where she saw the particle arriving on any given run of the double slit experiment, while still maintaining that she  can still reliably inform him about the conclusions she has arrived at about the mathematical formalism that best represents the results of the experiment. So then Alice and Bob can come to  agree that the formalism of quantum mechanics has normative force for both of them, even if they fail to agree on what happens during individual experiments.  \cite{elia2026intersubjectiveagreementmeasurementoutcomes} seem to be suggesting something like this when they  maintain that intersubjectivity worries are resolved by `distinguishing between intersubjective agreement about states/outcomes and intersubjective agreement about how to use the quantum formalism.'

But there are many problems with this strategy. First of all, it is quite unclear how to justify the hypothesis that communication sometimes succeeds and sometimes fails in this strange patchwork way - in the absence of any systematic story it looks like an obviously ad hoc fix-up job. Second, this approach assumes that the quantum world can be kept largely separated from the non-quantum world, but in fact this is not viable, because experimenters  can arrange to make other things depend on the results of quantum measurements. 

For example, suppose Alice uses the result of the spin  measurement to decide where she is going to have her birthday party. Then, if she can't reliably communicate the outcome to Bob, it follows that she will not be able to reliably tell Bob where her birthday party is; Bob will hear her saying a location and, since he can never find out that he heard the wrong thing, he will necessarily go to the location and find what appears to be Alice's party there, but from Alice's point of view she might be having her party somewhere else entirely. Or more dramatically, Alice could use the result of the spin measurement measurement to decide whether she will blow up the Earth or not, and then Alice and Bob will potentially fail to agree on whether they themselves and the rest of humanity   exist!

In this way, failures to communicate about quantum measurement outcomes entail that Alice and Bob can end up with wildly incompatible realities, and it seems very challenging to accommodate such possibilities whilst also  maintaining that Alice and Bob can reliably communicate about things like what the state update rule is. For example, suppose Alice decides whether or not to blow up Earth based on the result of a quantum measurement, and then later Bob, perceiving that the world still exists, arranges with Alice to do a series of double slit experiments so they can share their conclusions about  the mathematical formalism that best represents the results of the experiment. But it is possible that from her own perspective Alice destroyed  Earth and herself along with it, and in that case Bob is not really having a conversation with her or indeed with anyone, so it certainly cannot be   right that the high-level information is reported reliably in that case. Thus it seems unworkable to  cordon off some high-level structural information which gets reported correctly even when the more detailed information about measurement outcomes fails to be reported, and therefore ruling out the communication of measurement outcomes inevitably leads to the conclusion that communication in general is not reliable.

\subsubsection{Less normativity}
 
Of course, there is always the option for the QBist to simply weaken the claim about normativity and retreat to the statement that each of us should simply believe that quantum mechanics has normative force for ourselves, while  declining to consider whether the same is true for other observers. 

This to some extent addresses the second class of worries, but some version of the first class of worries still persists: in this picture any social practices that you might have used to bolster your confidence in  the claim that quantum mechanics has normative force for you personally will be undermined, and thus one may worry that such an approach  renders the whole quantum formalism into nothing more substantive than a personal opinion.  

Additionally, this approach  significantly undercuts the motivation for QBism in the first place. For as noted in section \ref{Wigner}, one of the key motivations for suggesting that the quantum state is subjective is precisely the idea that such a move allows us to maintain that in situations like the Wigner's Friend scenario, both the Friend and Wigner can apply quantum mechanics in the usual way from their own point of view without either of them being wrong. Whereas if  Wigner is only licensed in thinking that quantum mechanics is normative for him and not  for the Friend, then he has no reason to suppose the Friend should be applying quantum mechanics anyway, so the conflict described in section \ref{Wigner} cannot arise. If quantum states are, as far as any one person knows, only relevant for that one person, then there is  no need to make the quantum state  subjective at all - quantum states just become objective facts about one particular person's experiences. So this kind of view looks quite unstable and potentially still self-undermining.

\subsubsection{Presupposing communication}

A number of existing QBist discussions of intersubjectivity appear to understate or misconstrue the nature of the problem. Of course, this may be because they do not actually intend to adopt the No Communication response to the simple dilemma and are implicitly assuming a different resolution, or else because they simply have not decided which resolution they favour. But in any case, it should be emphasized  that QBist responses to the intersubjectivity question which simply \emph{presuppose} the reliability of communication cannot possibly help to address the problems that arise within the No Communication version of QBism which explicitly denies the reliability of communication.

For example, \cite{pittphilsci19354} seems to suggest that QBism's intersubjectivity problem is the same as the standard subjective Bayesian problem of different agents starting out with different prior credences, and thus he proposes  that `concordance between
credences can be established via appeal to the kinds of devices that Bayesians use in general, such as arguments that show that updating  different prior probabilities in the light of new but common information will lead to convergence of the `posterior' probabilities.' This would be a reasonable answer within the No Past-Oriented Updating approach, but of course it can't be used within the No Communication approach,  because convergence theorems only work conditional on the assumption that the observers are looking at the same sequence of measurement results, whereas the whole point of the No Communication approach is that agents observing the same measurement result do not generally see the same outcome.  

Similarly, \cite{elia2026intersubjectiveagreementmeasurementoutcomes} argue that an `operational formalism articulates a notion of intersubjective truth relative to the theory. This standard of truth gets shared among practitioners when they are trained on the formalism, and that is what, in practice, specifies the possible convergence or divergence of observation.' This way of thinking about the scientific community could certainly work within the No Past-Oriented Updating approach, but it cannot be used within the No Communication approach, because it presupposes that practitioners are actually able to share something when they communicate about the formalism and so it does nothing to address the problems that arise within a version of QBism which explicitly maintains that practitioners cannot share anything when they communicate about the formalism.

\subsubsection{New analyses of communication \label{analysis}}

Another possible strategy for the QBist involves offering some novel analysis of the concept of communication such that we can identify a sense in  which it is true to say that communication still plays the requisite epistemic role in a QBist context.  

However, in  order to make the No Communication response to the simple dilemma work, we obviously need to be able to say that communication does \emph{not} succeed in the specific operational context of the simple dilemma, since that is the whole point of the response. So strategies of this kind all face a similar problem: either they do not actually succeed in reassuring us that QBism allows communication in the sense necessary to address the epistemic worries, or else they \emph{do} succeed in giving us such reassurance, but in so doing  they are really just ruling out   No Communication   as a response to the simple dilemma and therefore   we will just have to take one of the other approaches instead. 

For example \cite{elia2026intersubjectiveagreementmeasurementoutcomes} suggest that the QBist doesn't need a special principle guaranteeing intersubjectivity because `language-use, including all our theoretical and experimental discourses, is inherently intersubjective' and `the model of a private individual is not the right way to conceptualize subjectivity.' For present purposes I will just accept these principles as stated. The problem is that if the QBist is taking the No Communication route, then it is an explicit element of their worldview that communication does \emph{not} succeed, and thus they have explicitly chosen to reject the idea that language-use is inherently intersubjective; the epistemic difficulties in the No Communication route cannot be addressed just by restating  principles that this kind of QBist has deliberately chosen  to reject. 

Similarly,  \cite{French2024-FREPPA-10} (writing not primarily about QBism, but about a related approach based on ideas due  to \cite{LondonBauer}) suggests a response to worries about intersubjectivity based on a picture in which `communalization is achieved by ‘abstracting away’ from the individual ... (such that) a collective ‘scientific perception’ can be created in which a second observer, looking at the same apparatus, will make the same observation.' Could an approach such as this solve the  QBist's problems? Not within the context of the No Communication response, because insofar as this strategy  succeeds, it undermines the No Communication response: the whole point of such a response to the simple dilemma is precisely  to be able to say that observers do \emph{not} necessarily make the same observations when they look at the same apparatus, in order that such observations cannot be used to prove that one of them is right and the other is wrong. So if the `collective scientific perception' account actually succeeds in grounding the expectation that both observers make the same observation, then it entails that we cannot take the No Communication response.

Likewise, \cite{elia2026intersubjectiveagreementmeasurementoutcomes} appear to suggest that we should say that intersubjectivity holds in QBism by definition whenever the circumstances pass all the usual checks one might do from one's own first-person perspective: `That is, we can ask why we agree. When we make this inquiry, we do so with reasons from our own experiences, such as Wigner and Alice both being able to inspect the device after the lab is opened.' And indeed, it is true that this kind of evidence would normally be regarded as good reason to think that communication is successful - but that is just a restatement of why the No Communication route seems like an unappealing answer to the simple dilemma, since it requires us to override all of this evidence and assert that communication nonetheless does not succeed! If the QBist is choosing to take the No Communication route, then they are deliberately and voluntarily choosing to override all of the first-person checks that would normally convince us that we are successfully communicating with others, so simply pointing out that all the first-person checks still look normal in QBism does nothing  to help here.

\subsection{No comparison \label{nocomparison}}

A twist on the No Communication approach arises within the last option described in section \ref{dilemma} - the radically  relational strategy which simply forbids all comparisons between Alice's point of view and Bob's point of view, in line with similar strategies adopted within views like relational quantum mechanics \citep{pittphilsci19664}.

I have placed this approach in the No Communication category because it encounters problems similar to those already discussed in this section. If there is simply no relationship between the perspectives of Alice and Bob, then clearly it  is not  the case that there exists some form of communication which can  ensure that Bob comes to know what Alice has seen, in an absolute sense, since that would amount to a relationship between the perspectives of Alice and Bob. Thus we have all the same worries about how to justify the  use of communication in scientific practice and the commitment to the universal normativity of quantum mechanics.

Of course, there are still some differences between the two cases: in the ordinary No Communication scenario we can say explicitly that when Alice and Bob communicate they do not agree, whereas in the No Comparison scenario, we can say that it is not the case that Alice and Bob agree but we cannot explicitly say that they do \emph{not} agree  - in some sense this strategy amounts to a rejection of the law of the excluded middle. 

However, the distinction between the basic No Communication response and the No Comparison response seems irrelevant for the question of how communication is supposed to feature in scientific practice. For in order to use communication to justify the claim that quantum mechanics has normative force for observers other than ourselves, we  need to  maintain that when we communicate, we \emph{do} reliably find out what other observers have observed, in order that we can then maintain that we have verified that quantum mechanics provides a good characterization of their observations too. It is no help  to simply say that when we communicate, we fail to disagree but we also fail to agree  - for that still tells us  nothing at all about what other observers have observed or  whether quantum mechanics provides a good characterization of their observations! 

Moreover, the No Comparison response faces the same issue as the basic No Communication response: any strategy we might adopt to try to fix the epistemology cannot be \emph{too} successful, or else it will simply prevent us from using No Comparison as a response to the simple dilemma. In particular, it will not help here to  argue that in this radically relational context the word `communication' must be redefined to refer to what each observer perceives within their own perspective, because insofar as this redefinition allows us to  say truthfully that Bob does find out what Alice has seen, then it just entails that we no longer have a viable response to the simple dilemma and therefore we will still have to adopt some other response. So at least on the face of it, the No Comparison approach does not seem better off as compared to the  ordinary No Communication approach. 

\section{Impossible Outcomes \label{impossibleoutcomes}}

The Impossible Outcomes possibility refers to the case where one or both of Alice or Bob obtains an outcome other than `up' or `down,' i.e. an outcome outside of what quantum mechanics considers to be possible. 

This option has been included largely for completeness, since it is difficult to see why even the QBist would find it appealing. It is more radical than the No Past-Oriented Updating approach, because one might hope that even if we cannot ever learn anything about specific quantum states and   transformations at least we can still look at the complete set of observed measurement outcomes in order to learn  which outcomes are possible - for example, the fact that measurements of spin only ever produce the results `up' and `down' seems to tell us something   qualitative  about the phenomenon of quantization in quantum theory, even if we can't draw the more detailed quantitative conclusions that would come from  the relative frequencies. But if we now say that measurements may produce results which are not permitted by the formalism at all - without thereby  demonstrating that there is a problem with the formalism! - then the mathematics of quantum theory seems to have become completely disconnected from any kind of observation at all.

\section{Phenomenology \label{phenomenology}}

  In this section, I will discuss the recent phenomenological turn within QBism and consider whether phenomenology can help to resolve the simple dilemma. 

First of all, it should be noted that the simple dilemma does not presuppose any particular account of epistemology, so the QBist still requires an answer to it even if they intend to adopt their own epistemology based in phenomenology. That is, it is certainly possible that the phenomenological approach may help remedy the problems associated with one or more of the options discussed above, but simply invoking phenomenology does not in and of itself excuse the QBist from specifying which one of the responses they intend to make and  how they will overcome the associated problems. Moreover,   in order to fix the problems it is not enough to simply refer in a general way to some preexisting phenomenologist idea; while such ideas may be part of the overall story, the dilemma set out above is concrete and specific to the context of quantum mechanics, so an adequate response needs to be equally concrete and specific to quantum mechanics. 

So what kind of assistance could phenomenology actually provide with regard to the specific details of the simple dilemma? First of all, 
 QBists have sometimes appealed to phenomenology to explain why QBism is allowed to treat the observer and the object of observation differently such that the observer falls outside of the quantum formalism.   \cite{French2024-FREPPA-10} - again discussing a view distinct from but similar to QBism -  writes `It is through the reflective regard-to that the Ego emerges as one pole of the relationship with the object and insofar as this regard is an act, conceived of as an essential phenomenological device, it cannot of course be described in quantum terms, since these properly belong to the ‘natural attitude’ which, of course, is what is under phenomenological scrutiny.'  However, even if   this approach succeeds  in general, it certainly  does not help with the simple dilemma, because we saw in section \ref{dilemma} that the dilemma can be stated without assuming that  the observers,  their observations or their acts of communication are modelled quantum-mechanically. Thus simply making a principled distinction between  the observer and the content of quantum mechanics is no help here.

Second, one might perhaps  hope to invoke phenemenology to give a justification for the normativity of quantum mechanics which is independent of empirical observations altogether. In this case we would not need past-oriented updating any longer and thus we could straightforwardly adopt the no past-oriented updating response.  However, it seems quite unlikely that there exists  an priori derivation from phenomenology alone which singles out quantum mechanics uniquely, and certainly no one seems to have made a serious attempt to formulate such a derivation, so at present this strategy does not seem very likely to succeed. 
 
 Another possibility would be to try to use phenomenology to fix the problems with the No Communication response. After all, phenomenology certainly has things to say about the nature and importance of intersubjectivity and the social world \citep{schutz1967phenomenology} so one might hope that it can offer some  distinctive account of the nature of communication which can address the epistemic worries.

However, as we saw   in section \ref{analysis}, existing responses of this kind usually take the form of general, high-level philosophical reflections on communication and intersubjectivity, whereas what is needed to  successfully respond to the simple dilemma is to show concretely how such principles can make it reasonable for a QBist to simultaneously adopt the No Communication route while also maintaining that the social methods of science make sense and that it is reasonable to believe that quantum mechanics has universal normative force. In particular, as emphasized in section \ref{analysis}, these kinds of responses need to walk quite a narrow line - they must  address the epistemic difficulties associated with the No Communication response, but they must do that \emph{without} simply rejecting the claim that there is no communication, since otherwise they have failed to resolve the simple dilemma!  Most existing phenomenological accounts of this topic implicitly or explicitly presuppose that some basic form of communication between observers is possible, so by themselves they do nothing to help with this issue. 
 
To summarize, it does not seem obvious that appeals to phenomenology can help resolve the simple dilemma, and  certainly what has been said on the matter so far is  not adequate. If phenomenology is to be useful here, the QBist must first say which of the responses to the simple dilemma as laid out in section \ref{dilemma} they are adopting, and then explain in clear, specific terms how phenomenology can help us make sense of   this particular operational scenario.

\section{Conclusion}
 
In this article, I have put forward a simple dilemma with the aim of clarifying what QBism is intended to be and how its epistemology is supposed to work. Because the dilemma is very simple and can be laid out in wholly operational terms, the QBist clearly needs to have some answer to it. And because the options laid out in section \ref{comparing} exhaust the logical space, it seems that such a response must take the form of stating clearly and unambiguously which one or more of these options they want to take. 

 As I have noted throughout this article, all of the possible responses (other than perhaps Impossible Outcomes) seem to receive some support from statements that QBists have made over the years, so it is genuinely unclear to me which answer the present-day QBists favour. A definitive response to the simple dilemma would be very helpful as a starting point to understand how quantum mechanics is supposed to be related to empirical evidence within the QBist picture.

Once the QBists specify which response they intend,  it will then be possible to discuss in more detail the extent to which QBism's specific philosophical commitments can be leveraged to address the epistemic problems which seem to afflict their chosen response. So let me finish by considering which options seem most viable for the QBist. 

First, although the response which denies  past-oriented state updating seems like a very natural choice given the commitments of QBism, it also seems quite  epistemically intractable: it is very difficult to make sense of the experimental evidence for quantum mechanics without allowing past-oriented state updating. Probably the most hopeful route here is the one which translates past-oriented state updating directly into future-oriented inductive updating, but if that is the intended answer, the QBists must do more to explain why intersubjective convergence on the correct states for certain experimental setups does not undermine their claim that quantum states are purely subjective, and how contradictions within an observer's credences about future measurement outcomes can be avoided. 

The No Communication option seems less distinctively QBist but also more tractable, because a number of relational approaches to quantum mechanics face a similar problem and some possible answers have already been pioneered, such as the approach of \cite{rovelli2024alicesciencefriendsrelational} in the context of relational quantum mechanics, which in effect draws on  the principle of charity \citep{Davidson1973-DAVRI-2}. Not everyone agrees that this solves the problem for relational quantum mechanics, but in any case the QBist could potentially consider pursuing a similar route - although, as noted above, they face a challenge in getting something of this kind to work without simply undermining the No Communication response. 

With that said, one might worry that if a viable formulation of QBism really requires  appealing to relational strategies for making sense of agential interactins, it  becomes unclear that QBism is distinctly different from  other relational approaches; in this case the `subjectivity' of quantum states would seem to reduce to the `relationality' of quantum states and thus the original motivations based in  Bayesian philosophy  seem to get lost. So if this is the approach  the QBists ultimately want to take, work is needed  to show how to apply the relevant account of communication  in the QBist context, and then to explain what sets this  `relational' version of QBism apart and gives it an advantage over  other relational views on the market. 

If none of these routes succeed, the QBist seems to be left with two final options. First, they could adopt the No Communication route and also give up on the idea that quantum mechanics has universal normativity, simply maintaining that \emph{you personally} have reasons to think quantum mehanics is normative for you and you shouldn't ask whether it is also normative for others. This seems almost tantamount to giving up on the idea that quantum mechanics is part of science at all, but it would at least be internally consistent. Or alternatively, they could adopt the route which denies past-oriented updating and then  simply double down and  maintain that despite all appearances, the reason for the normativity of quantum mechanics is not actually anything to do with empirical observations - it is just a coincidence that we arrived at quantum mechanics that way, and the real origin of its normativity it is something else altogether. This option seems rather farfetched and it is difficult to see how the implausible coincidence could be made to go away, but in any case, if that is the intention then it should surely be   an urgent priority for the QBist to explain the source of the normativity of quantum mechanics.

\section{Acknowledgements} 

This work was supported by the  John Templeton Foundation Grant ID 63209.

\end{document}